\documentclass[11pt]{article}
\usepackage{labpreprint}
\usepackage[T1]{fontenc}
\usepackage{graphicx}
\usepackage{tikz}
\usepackage{todonotes}
\usepackage{booktabs,tabularx,array}
\usetikzlibrary{arrows.meta,calc,positioning}
\colorlet{vibeNavy}{labaccent}
\colorlet{vibeBorder}{labgray!60}
\colorlet{vibeRule}{labgray!25}
\colorlet{vibePale}{labtint}
\colorlet{vibeMuted}{labaccent!55!labgray}
\definecolor{vibeWarn}{HTML}{94611B}
\definecolor{vibeGreen}{HTML}{28665B}
\usepackage{url}
\usepackage{placeins}
\providecommand{\Description}[1]{}
\providecommand{\ccsdesc}[2][]{}
\providecommand{\keywords}[1]{}

\title{Vibe-It: Tracking AI Code Contributions and Developer Decisions across Revisions}

\author{%
  Nam Huynh \and
  Samiul Mushfik \and
  Egawati Panjei \and
  Sanjana Mudduluru \and
  Jie Cao \and
  Sean Mackay \and 
  Sridhar Radhakrishnan \and
  Ze Shi Li}
\affiliation{University of Oklahoma, Norman, Oklahoma, USA}
\emails[ou.edu]{nam, smushfik, egawati.panjei, sanjana, jie.cao, snmackay, sridhar, zeshili}
\makeatletter
\gdef\lab@leftlogo{\includegraphics[height=0.36in]{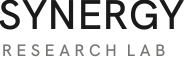}}
\gdef\lab@rightlogo{\includegraphics[height=0.38in]{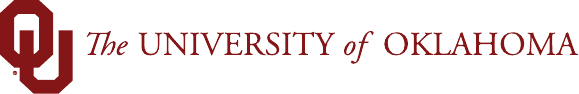}}
\makeatother
\codelink{https://github.com/ou-synergy/vibe-it}{github.com/ou-synergy/vibe-it}
\begin{document}

\begin{abstract}
Developers and artificial intelligence (AI) coding agents can edit the same code several times before a commit. Edits made between commits may never enter Git's history, and the prompts and decisions behind them can be lost. We present Vibe-It, a Visual Studio Code extension that keeps this history. Vibe-It automatically attributes an edit to an AI agent only when replaying a recorded agent operation reproduces the edit exactly. It then tracks the attributed text through later edits. A partly attributed line is labeled a possible human--AI mix, and its unattributed text is not credited to anyone. When later edits replace attributed text, a separate journal keeps the matched operation. Developers can also link a decision to the code it concerns and record a review of that code. If the code changes, Vibe-It marks the review as outdated and leaves the decision out of the context it prepares for the next agent task. Selected records can be shared through Git notes or as a GitHub pull-request summary. We describe the design and implementation of Vibe-It 0.9.5.
\end{abstract}

\maketitle

\section{Introduction}
Consider a developer who asks an artificial intelligence (AI) coding agent to implement quicksort. The developer decides that the result must keep duplicate elements. A later edit changes how the function partitions its input and may discard duplicates. If the earlier version was never committed, Git has no record of it. If it was committed, a Git diff shows the change but not why duplicates had to be kept.

Changes like this are easy to miss. In a study of programming with large language models (LLMs), Zamfirescu-Pereira et al.~\cite{zamfirescu2025beyond} found that participants struggled to keep up with code changes made by LLMs. Provenance tools such as Meta-Manager~\cite{horvath2024metamanager} and Tracybot~\cite{albu2026tracybot} help developers recover earlier code and see where it came from. Earlier code can still matter after it is replaced, especially when it carried out a developer's decision, as the code that kept duplicates did. Recovering that code, however, does not tell the developer whether the decision still holds for the current code.

We present \textbf{Vibe-It}, a Visual Studio Code (VS Code) extension that records the history of AI-assisted code before it is committed. Vibe-It automatically attributes an edit to an AI agent only when it can reproduce the edit by replaying an operation that the agent reported, and it follows the attributed text through later edits. A line that is only partly attributed is labeled a possible human--AI mix, because Vibe-It cannot tell who wrote the rest of the line. If the code that kept duplicates came from a matched agent operation, Vibe-It also keeps that operation in a separate journal, so the record remains after a later edit replaces that code.

With these records, developers can compare earlier versions of the code, such as the versions before and after the partitioning change. They can also record a decision, such as keeping duplicates, and link it to the code that implements it. After inspecting that code, they record a review. When the tracked code changes, Vibe-It marks the review as outdated. Vibe-It then leaves that decision out of any context the developer prepares for a later agent task. Developers can share selected records through Git notes or as a summary on a GitHub pull request. The central contribution of this report is a design that connects evidence-based AI attribution with decision review by tying each review to the revision of code that the developer inspected. This report describes version 0.9.5, which targets VS Code and VS Code-based editors such as Cursor.

\section{Related Tools and the Design Gap}
Several tools record the history of AI-assisted programming. CodeWatcher collects fine-grained editor events for studies of programming interactions~\cite{basha2025codewatcher}. RECAP links chat records to code history and reconstructs an interaction timeline~\cite{he2026recap}. Its attribution analysis compares proposed Copilot edits with recorded code changes using fuzzy line-level matching. Meta-Manager links code versions to development activity, including the origins of pasted code, so that developers can investigate provenance and design rationale~\cite{horvath2024metamanager}. Unlike RECAP's fuzzy matching, Vibe-It requires a recorded agent operation to reproduce an observed edit exactly, and it tracks the attributed text at the character level.

Other tools keep attribution as code evolves. Git AI records attribution during development and attaches line-level records to commits through Git notes~\cite{gitai2026docs}. Tracybot links code changes to Tasklets, which associate planning and implementation prompts with agent responses~\cite{albu2026tracybot}. Earlier Tasklets stay associated with a line as its code changes, and developers can export a Tasklet as a decision record. Vibe-It keeps attribution in two places. Annotations follow the text that survives, and a separate journal keeps matched operations after their text is gone. Decisions in Vibe-It are written by the developer and linked to the code they concern. When the developer records a review, Vibe-It saves which revision was inspected and later compares it with the current code.

ProjectMem keeps memory for agents. It records development decisions and failed attempts in an event log and serves summaries to agents through the Model Context Protocol (MCP)~\cite{projectmem2026}. Vibe-It starts from the code instead. The developer selects contributions for a task, and Vibe-It gathers the decisions linked to them, leaving out any decision whose review is outdated.

Table~\ref{tab:comparison} summarizes what each tool records and how that record is used, based on each tool's documentation. The comparison concerns design and makes no claim about accuracy or effectiveness. Vibe-It's design centers on linking each decision review to the revision of code that was inspected.

\begin{table}[!htbp]
\centering\small
\caption{Comparison of documented workflows for code provenance and developer decisions.}
\label{tab:comparison}
\renewcommand{\arraystretch}{1.2}
\begin{tabularx}{\linewidth}{>{\raggedright\arraybackslash}p{.24\linewidth}>{\raggedright\arraybackslash}X>{\raggedright\arraybackslash}X}
\toprule
\textbf{Tool} & \textbf{Recorded information} & \textbf{Principal use of the record}\\
\midrule
CodeWatcher~\cite{basha2025codewatcher} & Editor events & Analyze programming interactions\\
RECAP~\cite{he2026recap} & Linked chats and edits & Replay sessions and analyze AI use\\
Meta-Manager~\cite{horvath2024metamanager} & Code versions and development activity & Investigate provenance and rationale\\
Git AI~\cite{gitai2026docs} & Line attribution and agent sessions & Trace AI attribution through Git\\
Tracybot~\cite{albu2026tracybot} & Tasklets and their line histories & Recover prompts and export decision records\\
ProjectMem~\cite{projectmem2026} & Decisions and failed attempts & Retrieve context for agents\\
\midrule

\textcolor{vibeNavy}{\textbf{Vibe-It (this work)}} & AI-attributed spans, matched operations and reviewed revisions & Inspect contribution history and revisit decisions linked to changed code\\
\bottomrule
\end{tabularx}
\end{table}

\section{System Design and Implementation}
\label{sec:design}
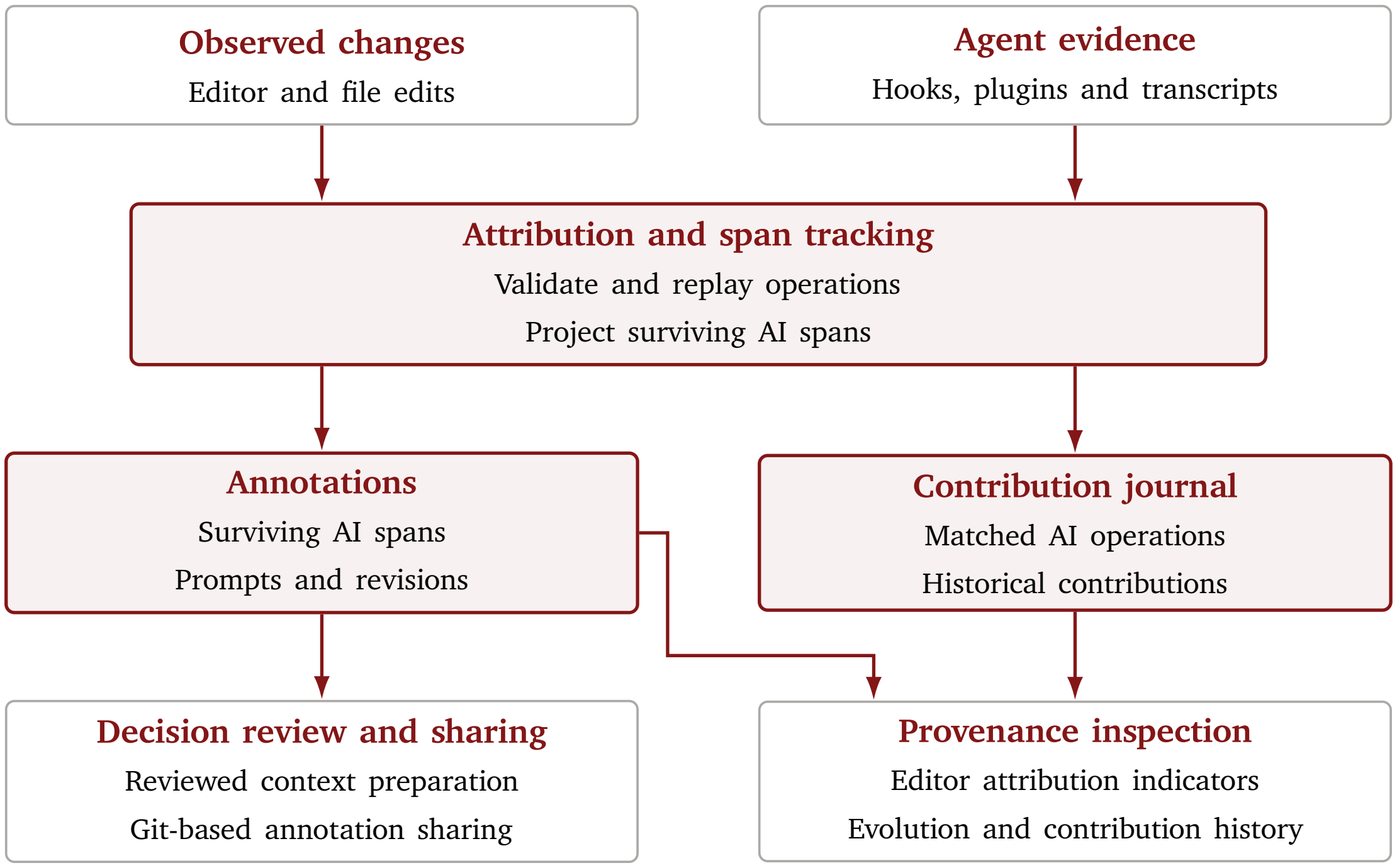
\begin{figure}[!htb]
\centering\resizebox{.92\linewidth}{!}{% Figure 1: Vibe-It 0.9.5 Robust Attribution.
% Inherits labaccent, labgray, labtint and the paper's roman font.

\begingroup
\begin{tikzpicture}[x=1cm,y=1cm,>=Latex,
  box/.style={
    draw=labgray!55,
    fill=white,
    rounded corners=2pt,
    font=\normalfont\rmfamily\footnotesize,
    align=center,
    inner sep=4pt,
    line width=.55pt
  },
  input/.style={
    box,
    text width=5.05cm,
    minimum height=1.00cm
  },
  core/.style={
    box,
    draw=labaccent,
    fill=labtint,
    line width=.8pt,
    text width=9.30cm,
    minimum height=1.25cm
  },
  record/.style={
    box,
    draw=labaccent,
    fill=labtint,
    line width=.8pt,
    text width=5.05cm,
    minimum height=1.20cm
  },
  view/.style={
    box,
    text width=5.05cm,
    minimum height=1.20cm
  },
  flow/.style={
    -{Latex[length=2mm,width=1.35mm]},
    draw=labaccent,
    line width=.8pt
  }
]

% Typography
\newcommand{\archtitle}[1]{{
  \color{labaccent}\bfseries
  \fontsize{8}{9}\selectfont #1
}}
\newcommand{\archbody}[1]{{
  \fontsize{7}{8}\selectfont #1
}}

% Input layer
\node[input] (obs) at (-3.18,0) {
  \archtitle{Observed changes}\\
  \archbody{Editor and file edits}
};

\node[input] (agent) at (3.18,0) {
  \archtitle{Agent evidence}\\
  \archbody{Hooks, plugins and transcripts}
};

% Attribution layer
\node[core] (track) at (0,-1.85) {
  \archtitle{Attribution and span tracking}\\
  \archbody{Validate and replay operations}\\
  \archbody{Project surviving AI spans}
};

% Record layer
\node[record] (anno) at (-3.18,-3.95) {
  \archtitle{Annotations}\\
  \archbody{Surviving AI spans}\\
  \archbody{Prompts and revisions}
};

\node[record] (journal) at (3.18,-3.95) {
  \archtitle{Contribution journal}\\
  \archbody{Matched AI operations}\\
  \archbody{Historical contributions}
};

% Interaction layer
\node[view] (review) at (-3.18,-6.05) {
  \archtitle{Decision review and sharing}\\
  \archbody{Reviewed context preparation}\\
  \archbody{Git-based annotation sharing}
};

\node[view] (inspect) at (3.18,-6.05) {
  \archtitle{Provenance inspection}\\
  \archbody{Editor attribution indicators}\\
  \archbody{Evolution and contribution history}
};

% Input connections
\draw[flow] (obs.south)
  -- (obs.south |- track.north);

\draw[flow] (agent.south)
  -- (agent.south |- track.north);

% Attribution connections
\draw[flow] (track.south -| anno.north)
  -- (anno.north);

\draw[flow] (track.south -| journal.north)
  -- (journal.north);

% Interaction connections
\draw[flow] (anno.south)
  -- (review.north);

\draw[flow] (journal.south)
  -- (inspect.north);

\coordinate (inspectentry)
  at ([xshift=-1.70cm]inspect.north);

\draw[flow] (anno.east)
  --++(.24,0)
  |- ([yshift=.38cm]inspectentry)
  -- (inspectentry);

\end{tikzpicture}
\endgroup}
\Description{Observed editor and file changes and agent evidence enter the attribution and span tracking mechanism. The mechanism validates and replays operations and projects surviving AI spans. Annotations and the contribution journal retain the resulting records. Both stores support provenance inspection. Annotations also support decision review, context preparation and Git sharing.}
\caption{Overview of Vibe-It. Annotations follow attributed text that survives later edits. The contribution journal keeps matched operations whether or not their text survives.}
\label{fig:architecture}
\end{figure}

Vibe-It attributes code changes by matching observed edits against evidence from AI coding agents, and it keeps the result in two records. An \emph{annotation} follows attributed text that survives later edits. It stores the text's location, source information, linked prompts and earlier revisions. We call the code that an annotation tracks a \emph{contribution}. The \emph{contribution journal} keeps each matched operation, even after later edits replace its text. Figure~\ref{fig:architecture} shows how developers inspect provenance through both records. Decision review and sharing build on annotations.

\subsection{Recording and Attributing Code Changes}
\label{sec:recording}
Vibe-It observes the contents of a document before and after each edit. We call this pair an observed \emph{transition}. A transition records what changed, and nothing in it identifies the author. To attribute a change to an AI agent, Vibe-It needs evidence of the agent's operations. For most agents, it collects this evidence through hooks or plugins that the developer configures. For Claude Code, it reads local transcripts, and native Claude Code hooks are experimental. Adapters translate each agent's supported file operations into a common form that Vibe-It can replay.

The matcher first narrows the candidate operations by file and workspace, and by session when that information exists. A candidate must also fall within the time interval of the transition, with a five-second tolerance. Vibe-It judges evidence that arrives late by the time of the transition, so the delay does not widen the interval. An operation that spans a longer interval can still match when native checkpoints, taken by the agent's hooks before and after the operation, corroborate it. A request timestamp alone does not widen the interval.

Vibe-It then replays each candidate operation on the earlier text. A match requires the replayed text to equal the later text exactly, after line endings are normalized. Vibe-It caps how many candidates and operations each search examines. If no single operation matches, and the search was not stopped by ambiguity or by these search limits, the matcher tries bounded sequences of operations. Whole-file writes face a stricter rule, because the final file that an agent reports may include changes made by another writer. A \texttt{Write} over nonempty content matches only when native checkpoints taken before and after the operation agree with the replay. Without checkpoints, a \texttt{Write} can match only a single transition from an empty file. Ambiguous or unsupported matches add no attribution.

One agent operation can produce several editor notifications. Vibe-It therefore matches individual transitions first and then examines contiguous groups of unmatched transitions within the search limits. It rejects candidate groups that overlap and operation identifiers that have already been used. A grouped match records the combined change but cannot show which operation produced each intermediate notification.

Each matched operation is stored with its source information, which names the coding application and the kind of model evidence the agent reported. Matches supported by agent hooks are labeled \texttt{verified-by-adapter}, and matches based only on Claude Code transcripts are labeled \texttt{inferred-by-correlation}. When hook and transcript evidence agree, the hook label is kept. Both labels describe the evidence behind an attribution and do not prove authorship. A model that the developer selected or requested is not necessarily the model that produced the response. When the evidence conflicts, Vibe-It may withhold attribution or leave the model unspecified.

\subsection{Tracking AI Attribution across Edits}
\label{sec:tracking}
A matched operation may change only part of a line. Vibe-It therefore stores attribution as \emph{spans}, which are character ranges expressed as half-open UTF-16 offsets. It does not assign a whole line to the latest source. When the editor reports validated coordinates for a change, Vibe-It uses them to locate the changed region. For a replacement, it aligns the old and new text forward and backward and keeps only the spans on which both alignments agree. For grouped insertions, validated coordinates can locate the added text even when identical lines make a whole-file diff ambiguous. Other grouped matches keep only the additions that both the individual transitions and the combined diff support. Annotation locations are derived from the resulting spans.

Later edits can replace part of an attributed span. Vibe-It carries the earlier attribution onto the text that survives and removes it from text that was replaced or cannot be located. Repeated text can make this projection ambiguous. When an individually matched replacement rewrites non-whitespace text that was entirely attributed to one AI source, Vibe-It checks two further conditions. The application and model evidence must agree, and no other earlier source may overlap the replacement. If both hold, Vibe-It infers that the source continues for spans it could not otherwise resolve. It labels the result \texttt{inferred-by-correlation} and records it separately from direct attribution, because the operation and prompt behind the surviving text remain uncertain.

Each line receives a label based on how much of its non-whitespace text is covered by surviving AI spans. When one recorded source covers all of it without conflict, the line is labeled \emph{AI only}, and complete coverage by several sources without conflict gives \emph{Multi-AI}. Partial coverage gives \emph{Possible human--AI mix}. This label marks incomplete attribution. The rest of the line may come from a developer or from an AI operation that Vibe-It did not capture, so Vibe-It does not credit it to a human. Lines without attributed text receive no label, and conflicting claims do not count toward coverage. When a matched single-line edit leaves span boundaries unresolved, the editor may mark the line as edited by the agent without attributing the whole line.

\begin{figure}[!htb]
\centering
\includegraphics[width=\linewidth]{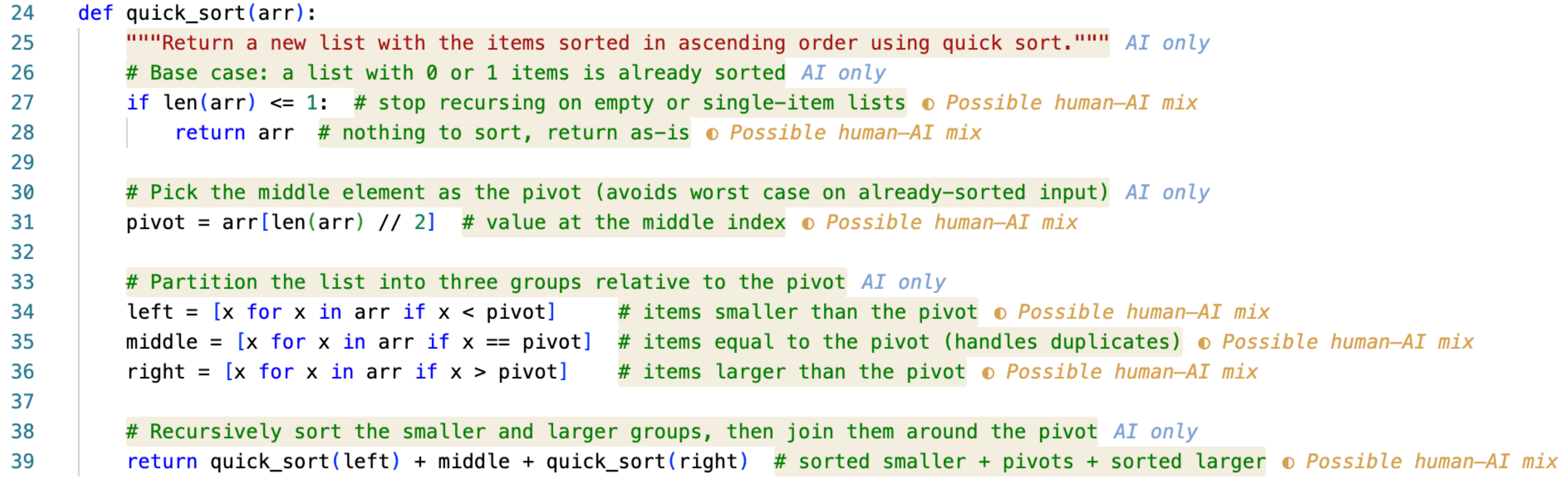}
\Description{A quicksort function displayed in the editor.
Highlighted spans indicate AI-attributed text, while
unhighlighted spans have no established attribution.
The editor distinguishes fully attributed lines from
partially attributed lines.}
\caption{Span-level AI attribution in Vibe-It.
Highlighted text is attributed to AI. Unhighlighted
text may come from a developer or from an AI
operation that Vibe-It did not capture.}
\label{fig:ownership}
\end{figure}

Figure~\ref{fig:ownership} shows these labels on a quicksort function. Full-line comments are attributed in full and labeled \emph{AI only}. On the other labeled lines, only the trailing comment is attributed and the code before it is not, so these lines are labeled \emph{Possible human--AI mix}. The function signature contains no attributed text and carries no label.

\subsection{Keeping Contribution History}
\label{sec:history}
A matched operation can matter after its text is gone, for example when it implemented a decision that a later edit undid. Before applying surviving spans, Vibe-It writes each matched operation to the contribution journal, together with its identifier and hashes of the observed document states. If the journal write fails, Vibe-It does not apply the attribution. If none of the text from a matched operation or group survives by the time Vibe-It applies the match, the journal marks the record as historical-only. Records stay in the journal when later edits remove their text. Operation identifiers already in the journal, including those from interrupted updates, cannot be matched again. File Contribution History shows the journal's operations next to the file's current AI coverage.

Annotations keep a second kind of history. Each annotation revision records the text of a contribution at one point, whatever produced the change. In the Evolution view of Annotation Studio, developers can pick the original capture, any retained revision or the current tracked text, and compare two of them in a read-only diff. Linked prompts appear when they were retained, and Prompt Archive lists recorded prompts across contributions. Vibe-It does not fill in a missing prompt link. A revision recorded from an unattributed edit is labeled \emph{Source unknown}, even when the contribution as a whole has AI source information.

\begin{figure*}[!t]
\centering

\includegraphics[width=0.55\textwidth]{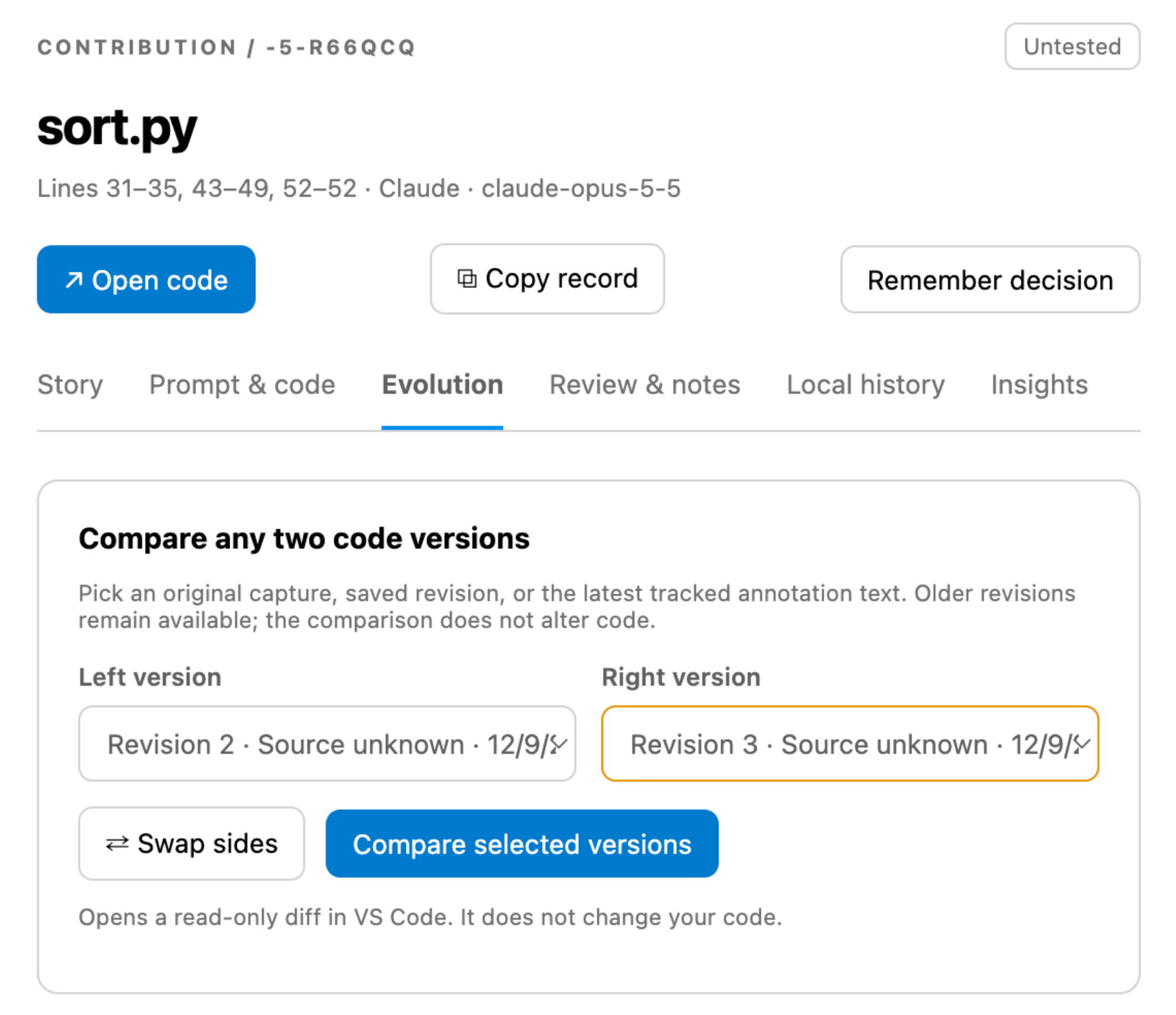}

\smallskip
{\small (a) Revision selection in Evolution.}

\medskip

\includegraphics[width=\textwidth]{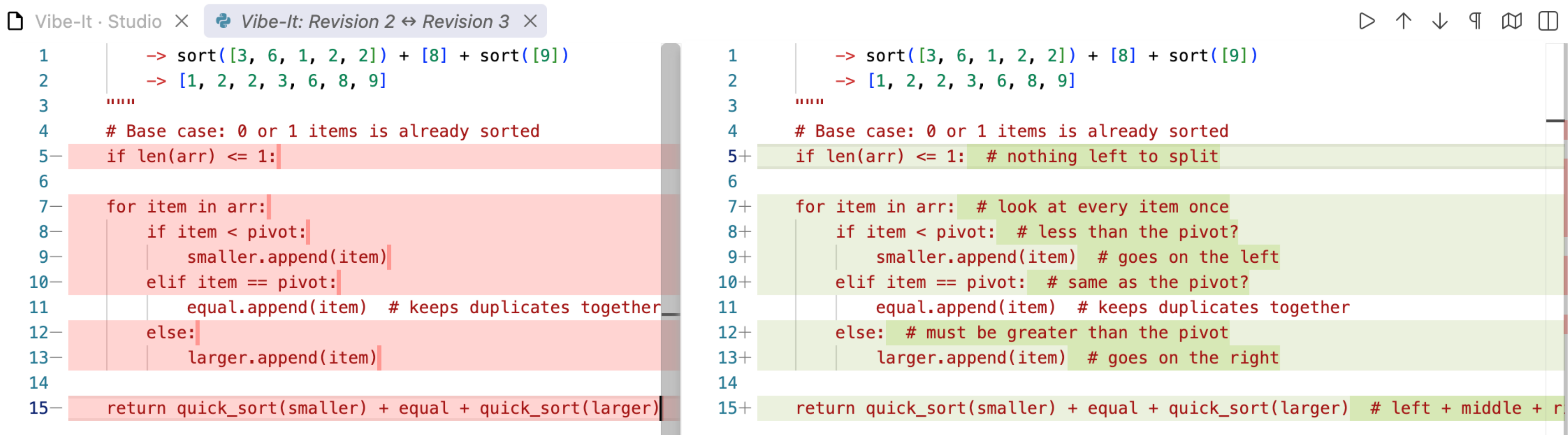}

\smallskip
{\small (b) Side-by-side comparison of the selected revisions.}

\caption{Code evolution in Vibe-It. Developers can select
two retained annotation revisions and inspect their
differences through a read-only comparison.}

\Description{The upper panel shows the Evolution tab
of a contribution associated with Claude, with Revision 2
and Revision 3 selected. The lower panel compares the
selected revisions of a quicksort implementation,
highlighting the addition of inline comments.}

\label{fig:evolution}
\end{figure*}

Figure~\ref{fig:evolution} compares revisions 2 and 3 of a quicksort contribution. Both revisions show \emph{Source unknown}, although the contribution itself is attributed to Claude. The comparison shows that revision 3 added inline comments.

\subsection{Reviewing Developer Decisions}
\label{sec:decisions}
A revision comparison cannot explain why the code was written as it was. With VibeGuard, developers can record a decision and its rationale, and optionally a rejected approach. They link the decision to one or more annotations. A newly created or amended decision starts in a review-required state. To record a review, the developer opens Preview Evidence, which shows the previously reviewed snapshot next to the current code. The recorded review, which the interface calls a review checkpoint, stores the annotation identifiers, revision numbers and content hashes of the text the developer inspected.

Vibe-It compares the stored revisions with the current linked annotations. If a revision number or content hash differs, the review is outdated and the decision returns to review-required. If an annotation is missing or a link cannot be resolved, Vibe-It cannot confirm a current review. The Review Queue groups these concerns by contribution and links each one to the affected code and decision.

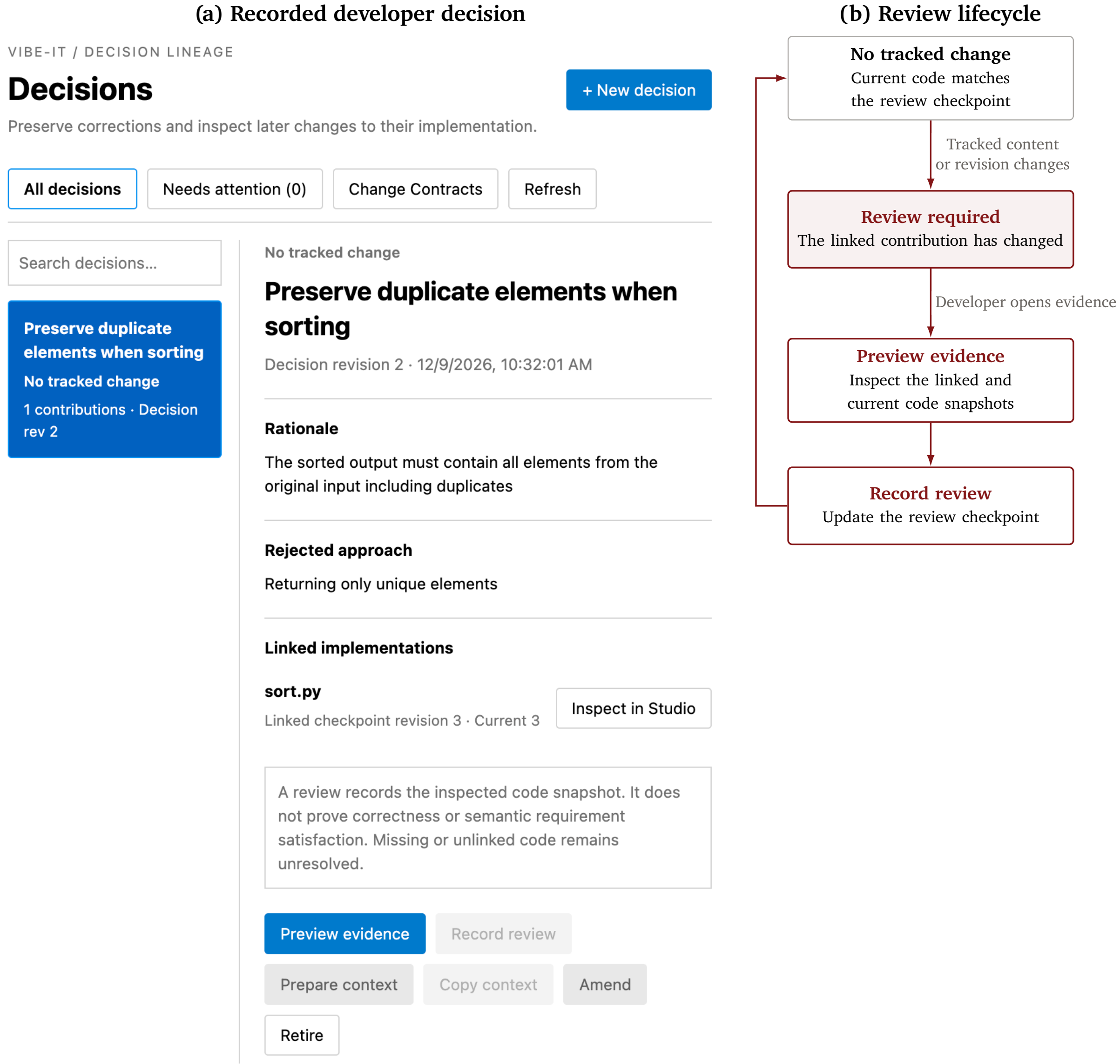
\begin{figure*}[!t]
\centering

\begin{minipage}[t]{0.64\textwidth}
\vspace{0pt}
\centering

{\footnotesize\textbf{(a) Recorded developer decision}\par}
\smallskip

\includegraphics[width=\linewidth]{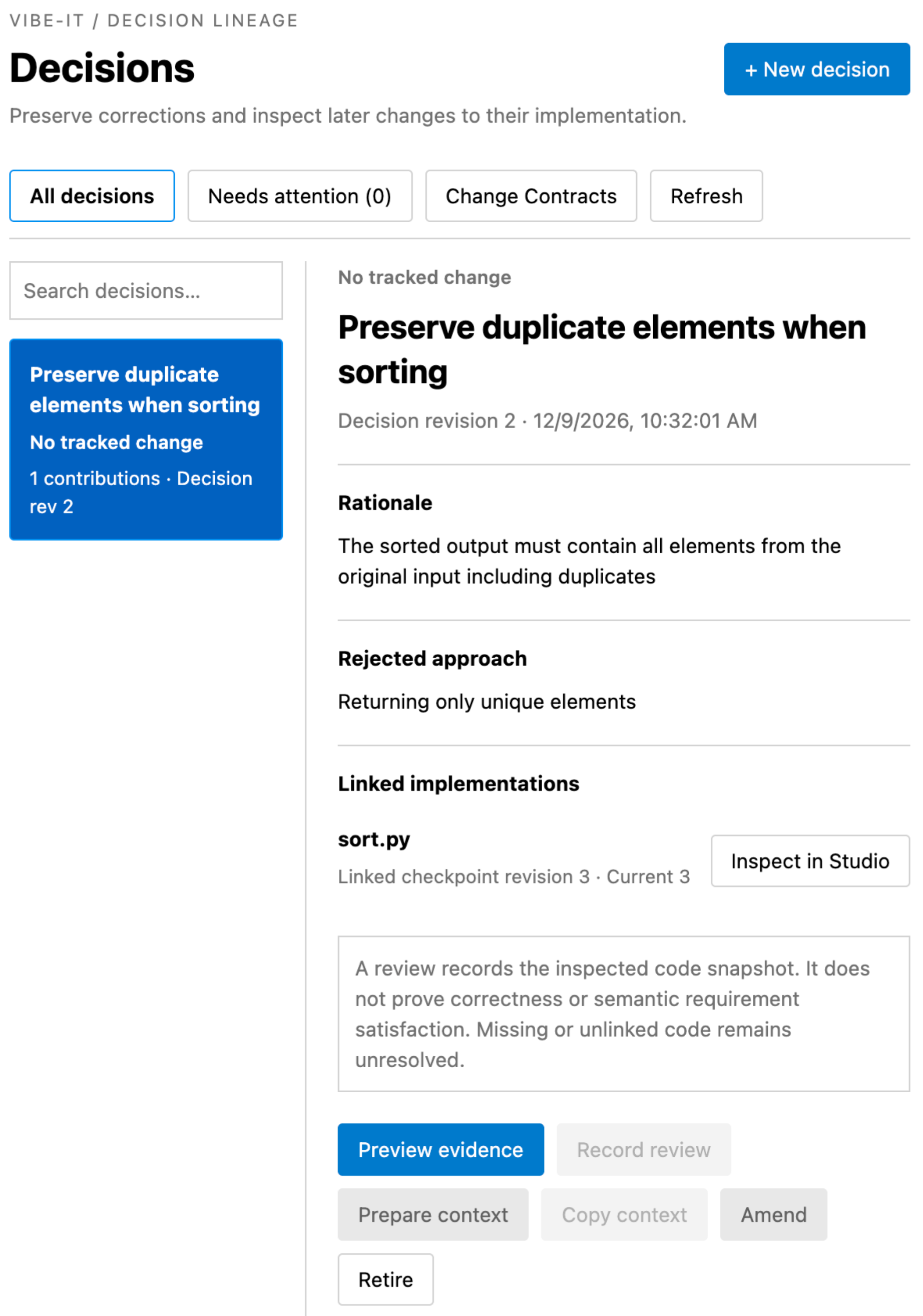}

\end{minipage}
\hfill
\begin{minipage}[t]{0.33\textwidth}
\vspace{0pt}
\centering

{\footnotesize\textbf{(b) Review lifecycle}\par}
\smallskip

\resizebox{\linewidth}{!}{%
    % Normal review lifecycle for a resolvable linked contribution.
% Uses the paper's existing labaccent, labgray, and labtint colors.
\begingroup
\begin{tikzpicture}[
  >=Latex,
  state/.style={draw=labgray!55,fill=white,rounded corners=2pt,
    line width=.55pt,text width=4.65cm,minimum height=1.35cm,
    align=center,inner sep=5pt,font=\normalfont\rmfamily\footnotesize},
  pending/.style={state,draw=labaccent,fill=labtint,line width=.8pt},
  action/.style={state,draw=labaccent,fill=white,line width=.8pt},
  flow/.style={-{Latex[length=2mm,width=1.35mm]},
    draw=labaccent,line width=.8pt},
  transition/.style={font=\normalfont\rmfamily\scriptsize,
    text=labgray,align=center,inner sep=2pt,fill=white}
]

\node[state] (reviewed) at (0,0) {
  \textbf{No tracked change}\\
  {\scriptsize Current code matches the review checkpoint}
};

\node[pending] (required) at (0,-2.65) {
  {\color{labaccent}\textbf{Review required}}\\
  {\scriptsize The linked contribution has changed}
};

\node[action] (inspect) at (0,-5.30) {
  {\color{labaccent}\textbf{Preview evidence}}\\
  {\scriptsize Inspect the linked and current code snapshots}
};

\node[action] (record) at (0,-7.50) {
  {\color{labaccent}\textbf{Record review}}\\
  {\scriptsize Update the review checkpoint}
};

\draw[flow] (reviewed.south) --
  node[transition,right]{Tracked content\\or revision changes}
  (required.north);
\draw[flow] (required.south) --
  node[transition,right]{Developer opens evidence}
  (inspect.north);
\draw[flow] (inspect.south) -- (record.north);

% Return to the reviewed state after the developer records a review.
\coordinate (returnpath) at ([xshift=-.55cm]record.west);
\draw[flow] (record.west) -- (returnpath) |-
  (reviewed.west);

\end{tikzpicture}
\endgroup%
}

\end{minipage}

\caption{Decision review in Vibe-It.
(a) A recorded decision linked to a code contribution.
(b) Changes to the linked implementation require
another review. Developers inspect the code before
recording a new review checkpoint.}

\Description{The left panel shows a recorded decision
to preserve duplicate elements when sorting, including
its rationale, rejected approach, and linked
implementation in sort.py. The right panel illustrates
how changes to a linked contribution make a recorded
review outdated and how developers update the review
checkpoint after inspecting the code.}

\label{fig:decision}
\end{figure*}

Figure~\ref{fig:decision}a shows a decision to preserve duplicate elements when sorting, with its rationale and rejected approach. Its review points to revision 3, which is also the current revision, so the decision shows \emph{No tracked change}. Figure~\ref{fig:decision}b shows the lifecycle after a later change. The decision returns to review-required, and the developer inspects the changed code before recording a new review.

\subsection{Preparing Reviewed Context}
\label{sec:context}
For a later task, the developer selects the contributions that the task concerns in VibeContext. VibeContext gathers the decisions linked directly to those contributions. Only active decisions with current reviews are eligible for inclusion in the prepared context. Outdated, retired and unresolved decisions are left out. The developer inspects the prepared text, and Vibe-It checks the selection again before copying it to the clipboard. A local receipt records which decision versions were included. The developer then pastes the text into a coding agent. Vibe-It does not send the text itself, so the receipt records preparation and copying only.

\subsection{Implementation and Editor Compatibility}
\label{sec:implementation}
Vibe-It is written in TypeScript and JavaScript against the VS Code extension API, and its manifest requires version \texttt{\string^1.110.0}. It observes documents and draws attribution decorations through the editor API, and its inspection views run as webviews. None of these mechanisms depend on the editor's built-in AI assistant, so the extension targets VS Code-based editors such as Cursor as well as VS Code itself.

Running in such an editor does not give Vibe-It access to agent operations. Each agent needs its own integration to supply the evidence described in Section~\ref{sec:recording}. Version 0.9.5 includes integrations for Claude Code, GitHub Copilot, Gemini CLI and OpenCode. The Cursor Agent and Cline integrations and native Claude Code hooks are experimental, and Codex capture is an opt-in beta. Cline's hook setup works only on macOS and Linux. An integration records new model identifiers as the agent reports them, without a fixed list of models, but a new operation format needs a new adapter. Capture diagnostics report the editor and API version and any search limits or conflicting evidence encountered during matching.

Annotations, decisions and the contribution journal are stored in local workspace state, and agent evidence is collected locally. Attribution and review need neither a Vibe-It server nor a Git commit. Git is involved only when developers choose to share records.

\section{Collaboration}
\label{sec:collaboration}
Developers can share selected annotation records as a \emph{Review Capsule} linked to a Git commit. In Publish \& Review, the developer selects annotations for a package and checks the selected text against the current commit (HEAD) and the working file. A match confirms that the recorded regions appear in the committed code. It says nothing about who wrote them. Before saving, the developer can preview the capsule's exact contents. Raw prompts and earlier code snapshots are excluded unless the developer includes them.

A saved capsule is stored as a Git note under \texttt{refs/notes/vibeit}. Developers can push this notes reference so that collaborators who use Vibe-It can fetch the capsules for each commit. A separate action posts a summary comment to an existing GitHub pull request, provided that the pull request's head matches the capsule's commit. Posting the comment pushes neither the source code nor the notes. Reviewers can read the summary on GitHub without installing Vibe-It.

\begin{figure*}[!tp]
\centering

\includegraphics[
    width=0.85\textwidth,
    height=0.42\textheight,
    keepaspectratio
]{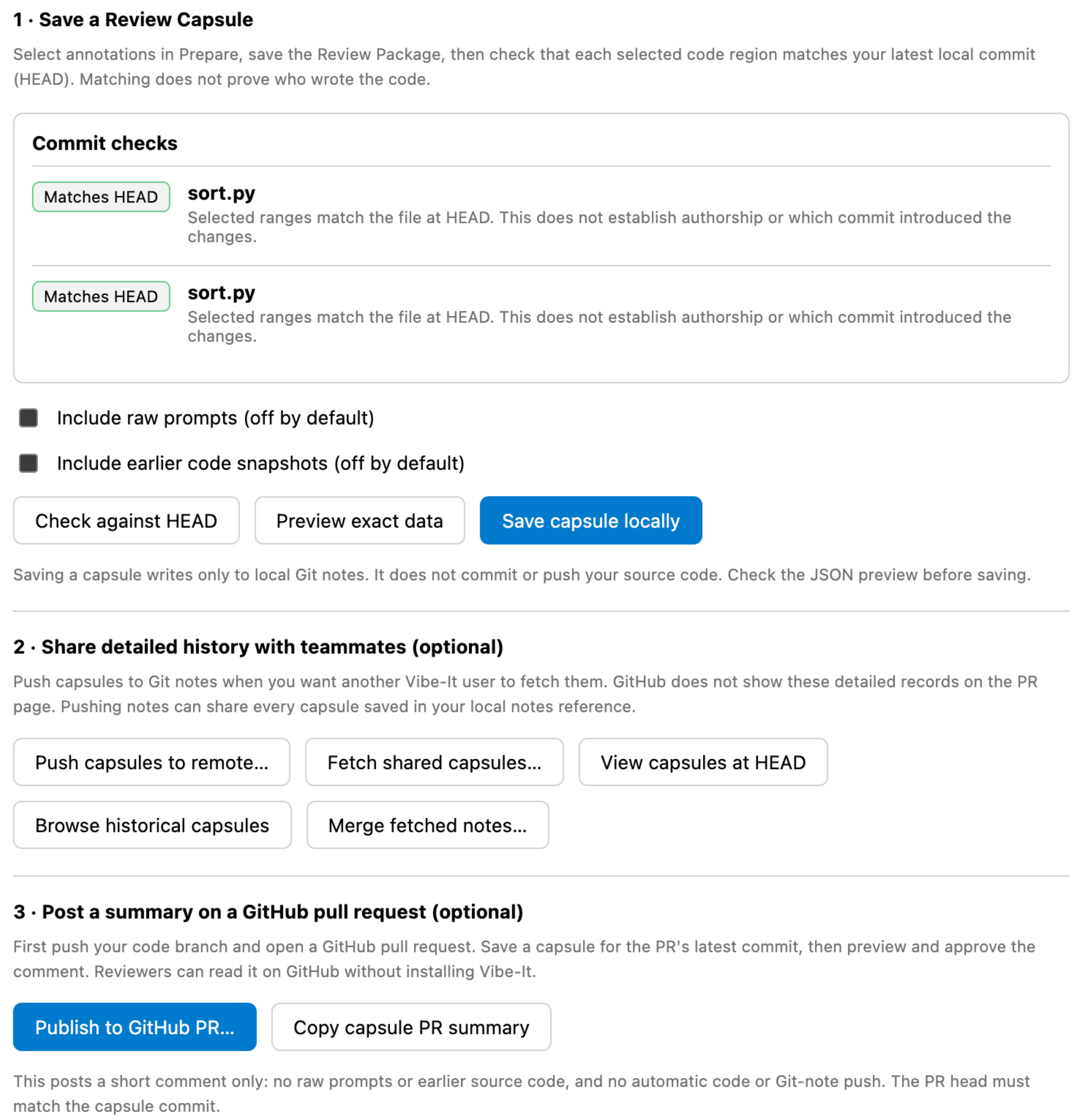}

\par\vspace{2pt}
{\footnotesize (a) Preparing and sharing a Review Capsule}

\par\vspace{6pt}

\includegraphics[
    width=0.85\textwidth,
    height=0.30\textheight,
    keepaspectratio
]{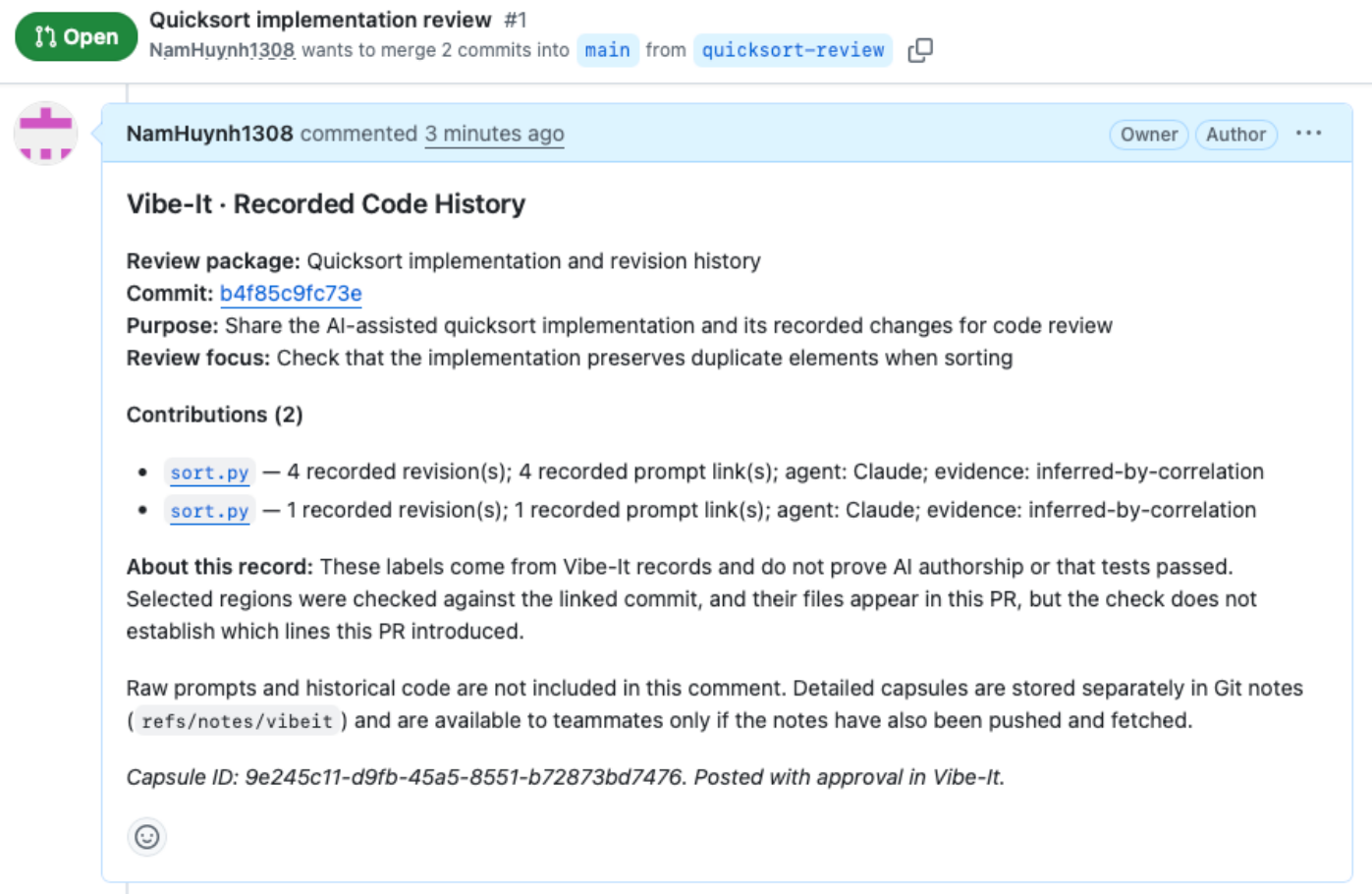}

\par\vspace{2pt}
{\footnotesize (b) Published GitHub review summary}

\Description{The upper panel shows two contributions
from sort.py matching the current commit, with options
for sharing Review Capsules through Git notes or
publishing a pull request summary. The lower panel
shows the published GitHub comment containing the
review purpose, recorded contributions, revision
counts, prompt-link counts, and attribution limitations.}

\caption{Sharing contribution records in Vibe-It.
(a) Preparing a Review Capsule and checking selected
contributions against the current commit.
(b) A published review summary in a GitHub pull request.}

\label{fig:collaboration}
\end{figure*}

Figure~\ref{fig:collaboration} shows two contributions from a quicksort implementation checked against the current commit, together with the resulting pull-request comment. For each contribution, the comment lists the recorded agent, the number of revisions and prompt links, and a note on what these records cannot show, such as who wrote the code. Each entry also shows the evidence label recorded for the contribution. Both contributions in this example carry the label \texttt{inferred-by-correlation}, so their attribution was inferred from correlated evidence.

\FloatBarrier
\section{Limitations}
\label{sec:limitations}
Vibe-It attributes only the operations that an integration reports and that it can replay within its search limits, so some shell writes, inline completions, delayed evidence and long bursts of edits remain unattributed. The stricter rule for whole-file writes favors avoiding false attributions and can miss genuine rewrites. When two agents make identical concurrent changes, Vibe-It cannot tell them apart. Attribution also follows text and does not interpret what the code means, so moving or refactoring code can lose it.

Vibe-It stores its records locally without encryption, and they can contain sensitive code and prompts. The prototype does not guarantee that records survive an interrupted update or an editor that closes during capture. Pushing a Git notes reference shares every capsule saved on it, including earlier ones.

A decision review records which code the developer inspected and does not show whether that code satisfies the decision. Agents may also ignore the decisions included in prepared context. We have not yet measured attribution precision and recall in live agent sessions, runtime overhead, or behavior across editors, agents and operating systems. We have also not studied whether reviewed decisions help developers catch edits that undo earlier decisions.

\section{Conclusion}
In Vibe-It, records of AI-assisted code outlast the edits that replace the code, and attribution is designed to rest on recorded evidence. New automatic attribution comes only from agent operations that replay exactly, and text without such evidence stays uncredited. Because each decision review refers to the exact revision that was inspected, the extension can tell developers when reviewed code has changed. Developers can then check whether their code still follows the decisions behind it as agents continue to edit it.

\bibliographystyle{unsrtnat}
\bibliography{references}
\end{document}